\documentclass[conference]{IEEEtran}

\usepackage[utf8]{inputenc}
\usepackage[T1]{fontenc}
\usepackage{cite}
\usepackage{amsmath,amssymb,amsfonts}
\usepackage{algorithmic}
\usepackage{graphicx}
\usepackage{textcomp}
\usepackage{xcolor}
\usepackage{booktabs}
\usepackage{listings}
\usepackage{url}

\begin{document}

\title{A Syntactically Oriented Method for Consistency Checking of EDTL Requirement Collections}

\author{\IEEEauthorblockN{Natalia Garanina}
\IEEEauthorblockA{\textit{Cyber-physical lab} \\
\textit{Institute of Automation and Electrometry}\\
Novosibirsk, Russia \\
garanina@iis.nsk.su}}

\maketitle

\begin{abstract}
Formal verification plays a critical role in developing reliable cyber-physical and industrial control systems, where specification errors can lead to severe operational failures. Event-Driven Temporal Logic (EDTL) provides a structured pattern for formalizing reactive system requirements, yet manual consistency checking becomes error-prone as specification sets grow and multiple modules are integrated. Existing static consistency-checking methods for EDTL rely on outdated formal semantics. In this paper, we propose a syntactically oriented consistency-checking method tailored to the updated formal semantics of EDTL. We formulate seven analytical inconsistency conditions based on trigger implication and evaluate pairwise requirement consistency without requiring an explicit model of the target system. The proposed algorithm is implemented in Java using the LogicNG library and integrated into an Eclipse Theia-based web IDE via the EDTL Language Server, providing real-time visual highlighting and diagnostic explanations of conflicting requirements. To validate the tool, we developed a Python-based synthetic test generator using SymPy and evaluated 500 generated requirement pairs, confirming accurate detection of all injected conflicts within two minutes.
\end{abstract}


\section{Introduction}

Today, numerous formal approaches exist to enhance software quality; however, they remain rarely adopted in practice, as businesses typically prioritize time-to-market over rigorous formal verification. Industrial automation represents a notable exception, where system safety, reliability, and maintainability are critical, making formal methods an essential engineering tool.

One of the primary challenges in developing such systems is the communication gap between process engineers (domain experts/customers) and software developers. Misunderstandings during the specification phase frequently lead to incomplete or logically inconsistent requirements, which can cause severe malfunctions and hazardous failures.

To facilitate the formalization and analysis of requirements for cyber-physical systems, we developed a requirement pattern based on Event-Driven Temporal Logic (EDTL)~\cite{zyubin2021}. Its formal semantics is defined in terms of Linear Temporal Logic (LTL)~\cite{pnueli1977} and first-order predicate logic.

As a software project scales, the number of requirements grows, and integrating distinct modules increases the risk of inadvertently introducing conflicts among them. Consequently, automated consistency checking of specifications becomes an urgent problem. In this work, we develop an algorithm for checking the logical consistency of EDTL formulas and integrate the resulting tool into an existing web-based Integrated Development Environment (web IDE).

Below, we review several relevant studies proposing approaches to the formalization and automated analysis of requirement sets --- particularly those addressing consistency, completeness, and satisfiability.

In~\cite{becker2018}, the concept of \textit{partial consistency} is introduced to detect conflicts between reactive requirements, where action execution is triggered by a specific event (analogous to EDTL notation). The authors focus primarily on cases where reactions to distinct triggers overlap in time, creating potential logical contradictions. Such conflicts are analyzed by pairwise comparison of temporal parameters across requirements. This approach strikes a balance between analytical completeness and computational complexity --- a trade-off between precision and performance that a consistency-checking algorithm for EDTL requirement sets must also achieve.

The authors of~\cite{bienmuller2016} from BTC Embedded Systems AG describe a specification modeling approach based on the graphical \textit{Simplified Universal Pattern} (SUP). Within this framework, each requirement consists of two core elements: a trigger (the initiating event) and an action (the system's response). For SUP specifications, an automated consistency-checking method is proposed: a requirement set is deemed consistent if the number of valid system execution scenarios satisfying all requirements exceeds a predefined threshold. While this approach requires constructing a finite-state automaton and incurs higher computational complexity than the algorithm in~\cite{garanina2021}, it provides more complete, but yet not exhaustive verification.

In~\cite{luo2022}, the authors investigate the application of artificial neural networks --- employing deep learning and reinforcement learning --- to check the satisfiability of Linear Temporal Logic formulas over finite traces ($\text{LTL}_f$). The primary objective is to determine whether at least one valid execution trace exists that satisfies a given $\text{LTL}_f$ formula. Although the study restricts its scope to reachability over finite traces --- unlike the classical problem of analyzing all possible behaviors over infinite trajectories in standard LTL --- the neural approach demonstrated strong effectiveness for practical tasks. Nevertheless, strict determinism is paramount in formal verification: an algorithm must reliably identify both inconsistency and consistency, or explicitly report when a definitive answer cannot be established. Current neural network models lack such formal guarantees, which remains a major barrier to their deployment in safety-critical requirement analysis workflows.

For EDTL specifications, consistency-checking rules and an algorithm already exist~\cite{garanina2021}; however, they rely on an outdated formal semantics. That approach is syntactically oriented: rather than depending on a specific model of the target system, it evaluates the joint satisfiability of formulas across arbitrary models. As a result, developers do not need to formalize the underlying system model prior to analyzing requirements. The method assumes that the truth of the first requirement's trigger implies the truth of the second requirement's trigger; if this assumption fails, the algorithm cannot yield a definitive verdict. The tool performs pairwise checks against a set of inconsistency conditions (15 in the earlier semantics). Satisfying any single condition classifies a pair of requirements as inconsistent. Conversely, pairs are deemed consistent if the truth of an attribute in one requirement guarantees the truth of the corresponding attribute in the other, or if one of the requirements is tautological (identically true). In all other cases, the analyzer returns an inconclusive verdict (\texttt{UNKNOWN}).

The objective of this study is to develop a syntactically oriented consistency-checking method for EDTL requirement sets adapted to the updated formal semantics. The software implementation of the proposed approach enables the detection of logical conflicts directly during the specification authoring phase, substantially improving requirement quality. Upon completion, the tool automatically generates a pairwise comparison matrix. This table can be exported to external verification tools for deeper analysis of pairs whose consistency cannot be resolved purely syntactically and requires contextual information from a specific system model.

The remainder of this paper is organized as follows. Section~\ref{sec:preliminaries} introduces the necessary formal preliminaries. Section~\ref{sec:rules} establishes the consistency-checking rules. Section~\ref{sec:design} describes the checking algorithm and specifies the functional requirements for the consistency-checking software. Section~\ref{sec:implementation} details the software implementation and IDE integration. Section~\ref{sec:testing} presents the test-pair generator and experimental evaluation, followed by the Conclusion in Section~\ref{sec:conclusion}.

\section{Formal Syntax and Semantics of EDTL Requirements}
\label{sec:preliminaries}

An EDTL requirement specifies a combination of software system events that serve as its attributes, with each attribute expressed as a Boolean formula. Formally, an EDTL requirement is defined as a six-tuple of attributes~\cite{zyubin2021}:
$$    R = (trigger, invariant, final, delay, reaction, release)
$$

\begin{figure}[htbp]
    \centering
    \includegraphics[width=\columnwidth]{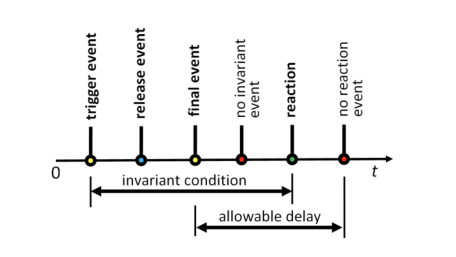}
    \caption{Graphical representation of EDTL requirement attributes.}
    \label{fig:edtl_attributes}
\end{figure}

The graphical interpretation of the temporal relationships among these attributes is illustrated in Fig.~\ref{fig:edtl_attributes}.

Below is a descriptive summary of each attribute:
\begin{itemize}
    \item \textit{trigger}: the initiating event from which the \textit{invariant} condition must hold;
    \item \textit{invariant}: a condition that must remain true starting from the occurrence of the \textit{trigger} event;
    \item \textit{final}: the terminating event after which the triggered system response must occur within the allowable delay;
    \item \textit{delay}: the permissible time interval following the \textit{final} event within which the system must produce a reaction;
    \item \textit{reaction}: a response that must become true no later than the expiration of the \textit{delay} interval after the \textit{final} event;
    \item \textit{release}: an event whose occurrence prematurely terminates requirement monitoring, marking the requirement as satisfied.
\end{itemize}

\begin{figure}[htbp]
    \centering
    \includegraphics[width=\columnwidth]{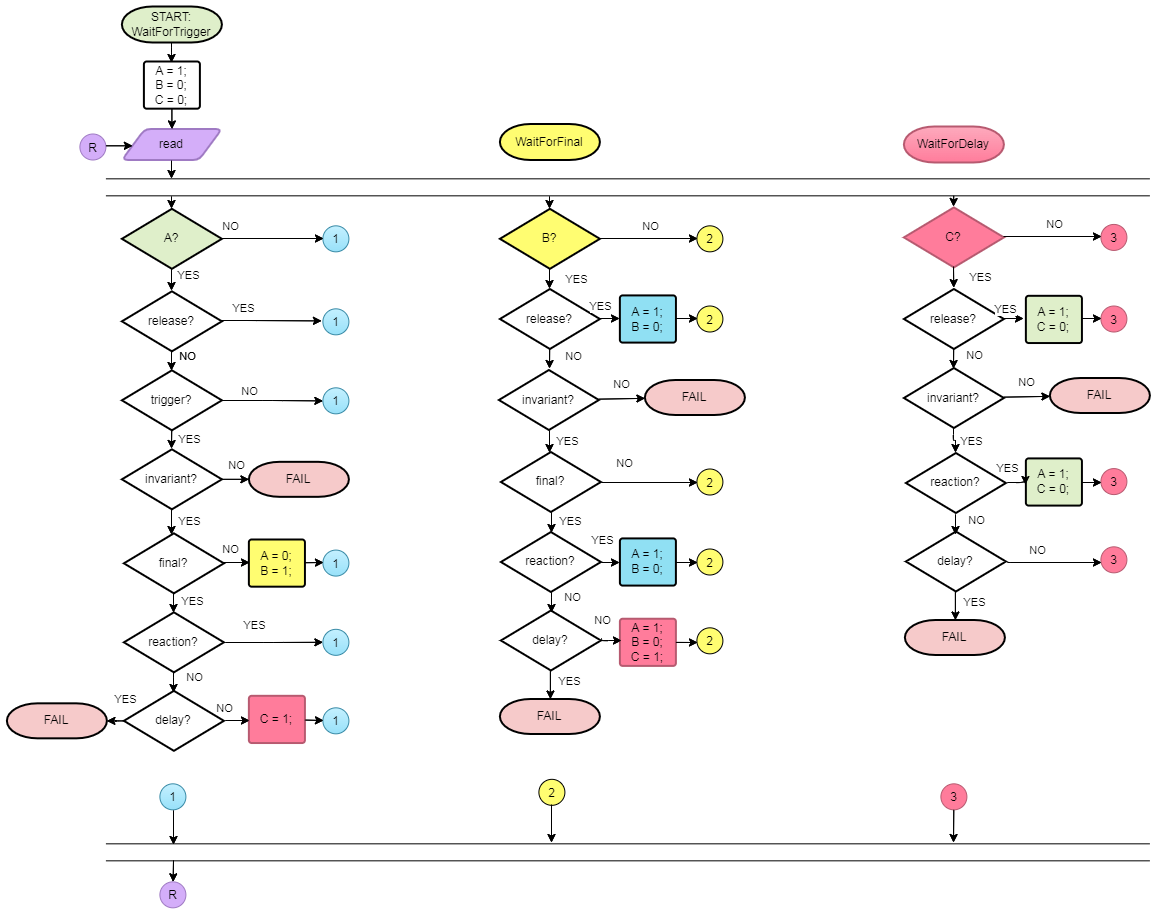}
    \caption{Flowchart of the finite-state automaton for an EDTL requirement.}
    \label{fig:edtl_automaton}
\end{figure}

To formalize the semantics of the EDTL language, a finite-state automaton was constructed, whose flowchart is shown in Fig.~\ref{fig:edtl_automaton}.

This automaton unambiguously defines the truth-value combinations of the attributes under which a requirement is satisfied or violated. Corresponding to this automaton, the updated formal semantics of an EDTL requirement is expressed as an LTL formula:
\begin{equation}
\begin{aligned}
    \Phi_R = \mathbf{G}\big(&(trigger \land \neg release) \rightarrow \big((invariant \land \neg final)\ \mathbf{W} \\
    &\big(release \lor (final \land ((invariant \land \neg delay)\ \mathbf{W} \\
    &\quad (release \lor (invariant \land reaction))))\big)\big)\big)
\end{aligned}
\label{eq:edtl_semantics}
\end{equation}

We consider an EDTL requirement for a software system satisfied if its corresponding LTL formula $\Phi_R$ holds on the system's model. Two requirements are considered inconsistent if the conjunction of their formal semantics is unsatisfiable within the system under analysis.

\section{Consistency-Checking Rules}
\label{sec:rules}

In this section, we define and justify the rules for checking the consistency of EDTL requirement pairs.

A requirement $R_2$ contradicts a satisfiable requirement $R_1$ if and only if no Kripke structure $M_{R_1}$ is a model for $R_2$; equivalently, the conjunction of their semantics is unsatisfiable across all models $M_{R_1}$, meaning there exists at least one initial path $\pi$ in $M_{R_1}$ such that:
 $$   M_{R_1}, \pi \not\models \Phi_{R_1} \land \Phi_{R_2} $$

Rewrite formula~\eqref{eq:edtl_semantics} in the general form $$\Phi_R = \mathbf{G}((trigger \land \neg release) \rightarrow A).$$ Accordingly, the semantics of two EDTL requirements $R_1 = (trig_1, inv_1, fin_1, del_1, rea_1, rel_1)$ and $R_2 = (trig_2, inv_2, fin_2, del_2, rea_2, rel_2)$ take the form:
 $$\begin{aligned}
   \Phi_{R_1} = \mathbf{G}((trig_1 \land \neg rel_1) \rightarrow A_1), \\
    \Phi_{R_2} = \mathbf{G}((trig_2 \land \neg rel_2) \rightarrow A_2) 
\end{aligned}$$

We assume that the activation of the first requirement's trigger implies the activation of the second requirement's trigger ($trig_1 \rightarrow trig_2$). This assumption enables the analysis of the simultaneous satisfiability of EDTL attributes, as demonstrated in~\cite{garanina2021}. Let $a \bullet b = \neg(a \land b)$ denote mutual exclusion, and let
 $$   TRG = (trig_1 \land \neg rel_1) \lor inv_1 \lor (trig_2 \land \neg rel_2) $$
Under the updated EDTL semantics, the inconsistency conditions for a pair $(R_1, R_2)$ are formulated as follows:
\begin{enumerate}
    \item $inv_1 \bullet inv_2$, $C_1 = \neg(TRG \rightarrow (fin_1 \land rea_1))$, and $C_2 = \neg(TRG \rightarrow (fin_2 \land rea_2))$;
    \item $rel_1 \bullet inv_2$ and $C_2$;
    \item $(fin_1 \land rea_1) \bullet inv_2$ and $C_2$;
    \item $rel_1 \rightarrow fin_2$, $rel_1 \bullet inv_2$, and $\neg((rel_1 \lor fin_2) \rightarrow (rel_2 \lor rea_2))$;
    \item $rea_1 \rightarrow fin_2$, $rea_1 \bullet inv_2$, and $\neg((rea_1 \lor fin_2) \rightarrow (rel_2 \lor rea_2))$;
    \item $fin_1 \rightarrow fin_2$, $fin_1 \bullet inv_2$, and $\neg((fin_1 \lor fin_2) \rightarrow (rel_2 \lor rea_2))$;
    \item $fin_1 \rightarrow fin_2$, $inv_1 \bullet \neg del_2$, $(inv_1 \lor fin_1) \bullet rel_2$, and $(inv_1 \lor fin_1) \bullet rea_2$.
\end{enumerate}

Because of the $(trig_1 \rightarrow trig_2)$ assumption, the verdicts produced by our algorithm are partial: there exist inconsistent requirement pairs $(R_1, R_2)$ for which the algorithm returns \texttt{UNKNOWN}. Verifying such pairs requires an explicit model of the control software or an automata-based satisfiability checking procedure.

To illustrate the application of these inconsistency rules, consider an elevator control system governed by the following two requirements:
\begin{itemize}
    \item $R_1$: If no calls are active upon timeout expiration and the elevator is not at the first floor, the elevator must return to the first floor.
    \item $R_2$: If there are no calls from inside the cabin or from any floor, the elevator must remain stationary.
\end{itemize}

Their formalization as EDTL attributes is presented in Table~\ref{tab:elevator_req}.

\begin{table}[htbp]
    \caption{EDTL Attributes for the Elevator Control System}
    \label{tab:elevator_req}
    \centering
    \scriptsize
    \setlength{\tabcolsep}{3pt}
    \begin{tabular}{@{}lcc@{}}
        \toprule
        & $R_1$ & $R_2$ \\
        \midrule
        \texttt{trigger} & $\neg Call \land Tout \land \neg At0$ & $\neg Call$ \\
        \texttt{invariant} & $\neg Call \land Tout \land \neg At0$ & $\neg Up \land \neg Down$ \\
        \texttt{final} & $\text{true}$ & $\text{true}$ \\
        \texttt{delay} & $\text{false}$ & $\text{false}$ \\
        \texttt{release} & $\text{false}$ & $\text{false}$ \\
        \texttt{reaction} & $Down$ & $\text{false}$ \\
        \bottomrule
    \end{tabular}
\end{table}

The LTL semantics of these requirements simplify to:
$$\Phi_{R_1} = \mathbf{G}\big((\neg Call \land Timeout \land \neg At\_0) \rightarrow $$ 
               $((\neg Call \land Tout \land \neg At0)\ \mathbf{W}\ (\neg Call \land Tout \land \neg At0 \land Down))\big)$
$$\Phi_{R_2} = \mathbf{G}(Call)$$

Evaluating the seven inconsistency conditions for $R_1$ and $R_2$ with $TRG = (\neg Call \land Timeout \land \neg At\_0) \lor (\neg Call \land Timeout \land \neg At\_0) \lor \neg Call$ yields:
\begin{enumerate}
    \item $\neg((\neg Call \land Timeout \land \neg At\_0) \land (\neg Up \land \neg Down)) \land \neg(TRG \rightarrow Down) \land \neg(TRG \rightarrow \text{false}) \not\equiv \text{TRUE}$
    \item $\neg(\text{false} \land (\neg Up \land \neg Down)) \land \neg(TRG \rightarrow \text{false}) \not\equiv \text{TRUE}$
    \item $\neg(\text{false} \land (\neg Up \land \neg Down)) \land \neg(TRG \rightarrow \text{false}) \not\equiv \text{TRUE}$
    \item $(\text{false} \rightarrow \text{true}) \land \neg(\text{false} \land (\neg Up \land \neg Down)) \land \neg(\text{true} \rightarrow \text{false}) \equiv \text{TRUE}$
    \item $(Down \rightarrow \text{true}) \land \neg(Down \land (\neg Up \land \neg Down)) \land \neg(\text{true} \rightarrow \text{false}) \equiv \text{TRUE}$
    \item $(\text{true} \rightarrow \text{true}) \land \neg(\text{true} \land (\neg Up \land \neg Down)) \land \neg(\text{true} \rightarrow \text{false}) \not\equiv \text{TRUE}$
    \item $(\text{true} \rightarrow \text{true}) \land \neg(\neg Call \land Timeout \land \neg At\_0) \land \neg((\neg Call \land Timeout \land \neg At\_0) \land \text{false}) \land \neg((\neg Call \land Timeout \land \neg At\_0) \land \text{false}) \not\equiv \text{TRUE}$
\end{enumerate}

Substituting the requirement attributes into the inconsistency conditions demonstrates that Conditions~4 and~5 evaluate to tautologies ($\text{TRUE}$). Consequently, requirements $R_1$ and $R_2$ are logically inconsistent under the fourth and fifth rules.

\section{Design of the Consistency-Checking Software}
\label{sec:design}

The consistency-checking algorithm performs pairwise comparisons across a requirement set. For each requirement, it constructs three lists identifying requirements that are inconsistent, consistent, or undetermined relative to it. These lists allow engineers to extract provably consistent subsets of specifications and isolate pairs requiring deeper verification via more rigorous model-checking techniques. The time complexity of the pairwise traversal is quadratic, $\mathcal{O}(n^2)$, with respect to the cardinality $n$ of the requirement set. The pseudocode of the pairwise checking routine is given in Listing~\ref{lst:consistency_checker}.

\begin{lstlisting}[caption={Pseudocode for pairwise consistency checking of EDTL requirements.}, label={lst:consistency_checker}]
type Req:
struct {
    name  : String
    trig  : Formula
    inv   : Formula
    fin   : Formula
    del   : Formula
    react : Formula
    rel   : Formula
}

consistencyChecker(reqs : array [n] of Req) {
    for i = 1 .. n:
        for j = i .. n:
            if i == j:
                res := isTriviallyFalse(reqs[i])
                result[reqs[i].name][reqs[i].name] := res
            else:
                res := decide(reqs[i], reqs[j])
                result[reqs[i].name][reqs[j].name] := res
                result[reqs[j].name][reqs[i].name] := res
    return result
}
\end{lstlisting}

In addition to pairwise checks, the algorithm evaluates each individual requirement for identical falsehood (Listing~\ref{lst:consistency_checker}, line~15). If a requirement formula is unsatisfiable (identically false), it is flagged as self-inconsistent; otherwise, it is marked as self-consistent.

\begin{figure}[htbp]
    \centering
    \includegraphics[width=\columnwidth]{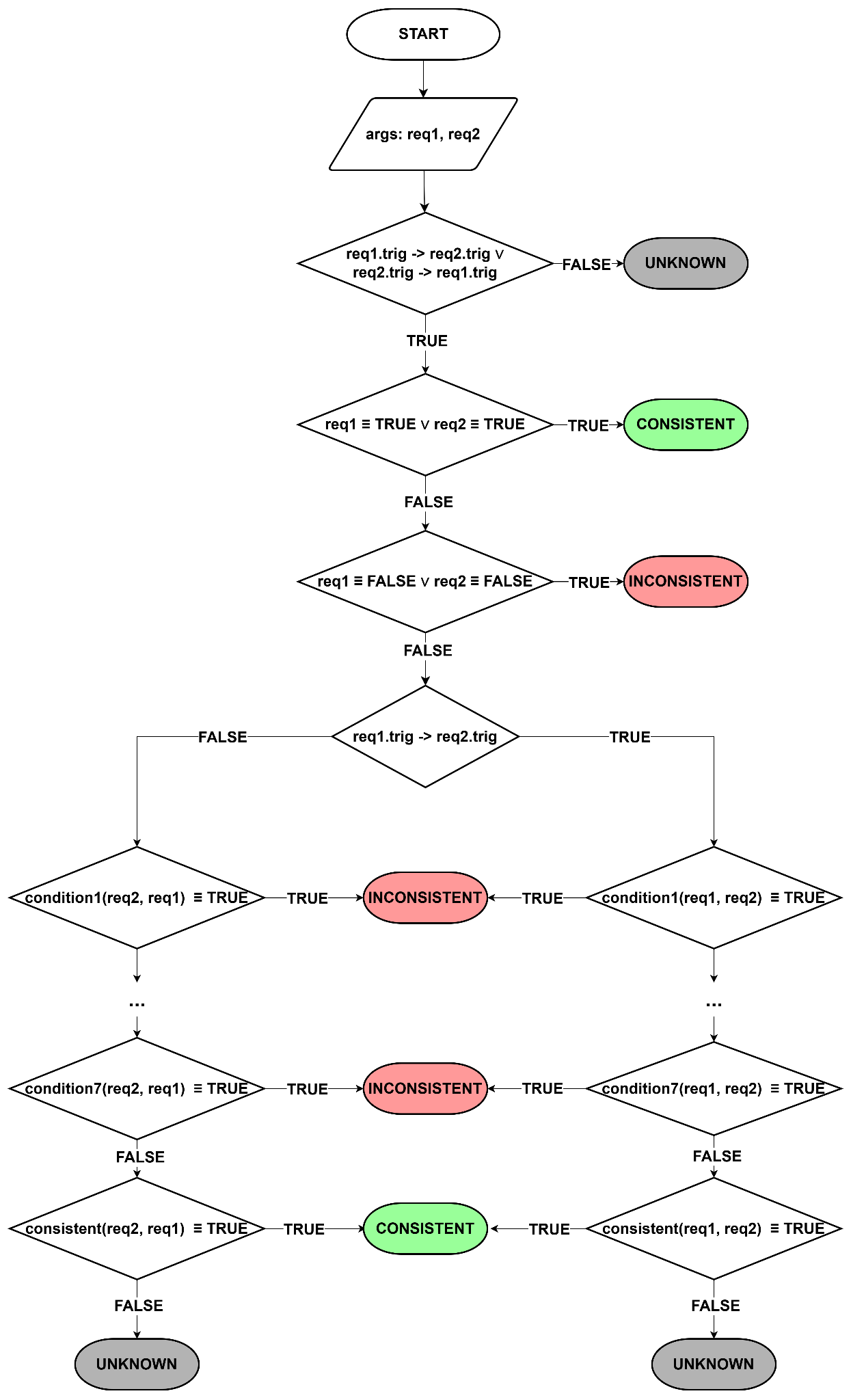}
    \caption{Flowchart of the \texttt{decide} function for pairwise consistency checking.}
    \label{fig:decide_flowchart}
\end{figure}

The control flow of the \texttt{decide} function, which determines the consistency status of a given requirement pair, is illustrated in Fig.~\ref{fig:decide_flowchart}.

First, the function checks the validity of the trigger implication between the two requirements. If neither $trig_1 \rightarrow trig_2$ nor $trig_2 \rightarrow trig_1$ is a tautology, syntactic analysis cannot yield a conclusive verdict, and the function returns \texttt{UNKNOWN}. Next, the attributes are substituted into the formal EDTL semantics, and the resulting formulas are tested for identical truth (tautology) and identical falsehood (contradiction). If either formula is identically false, it contradicts every other specification because the conjunction of any formula with an unsatisfiable formula is itself unsatisfiable. Conversely, if either formula is identically true, it is consistent with any other specification, provided the counterpart is not identically false (a case already ruled out in the preceding step).

If none of these boundary conditions apply, the core pairwise inconsistency check begins. First, the ordering of the pair $(R_1, R_2)$ is fixed according to the valid trigger implication, since the inconsistency relation is asymmetric. Next, the attributes of both specifications are substituted into the seven inconsistency conditions. If any condition evaluates to a tautology, the pair is classified as conflicting, and the function returns \texttt{INCONSISTENT}. Otherwise, a sufficiency check for consistency is performed: if the satisfiability of one requirement's attributes logically entails the satisfiability of the other's attributes, the specifications are deemed consistent, and \texttt{CONSISTENT} is returned. In all remaining cases, the function returns \texttt{UNKNOWN}.

The worst-case time complexity of the \texttt{decide} function is exponential with respect to the number of propositional variables occurring in the EDTL requirement attributes, due to the underlying Boolean satisfiability checks.

\begin{figure}[htbp]
    \centering
    \includegraphics[width=0.9\columnwidth]{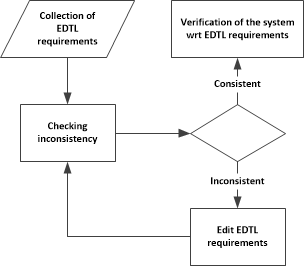}
    \caption{EDTL requirement authoring workflow with consistency checking.}
    \label{fig:dev_workflow}
\end{figure}

Based on domain analysis, we formulated the functional and non-functional requirements for the consistency-checking tool. The overall workflow of authoring EDTL specifications using the consistency-checking tool is depicted in Fig.~\ref{fig:dev_workflow}.

The software tool must satisfy the following requirements:
\begin{itemize}
    \item \textbf{Input format:} The program shall accept a set of EDTL requirements represented as a list of corresponding objects.
    \item \textbf{Pairwise classification:} For each analyzed requirement pair, the tool shall assign one of three verdicts: \texttt{CONSISTENT}, \texttt{INCONSISTENT}, or \texttt{UNKNOWN}.
    \item \textbf{Handling uncertainty:} Whenever syntactic rules cannot definitively establish consistency or inconsistency, the tool shall output \texttt{UNKNOWN}.
    \item \textbf{Result export:} A complete report of the pairwise verification results shall be exported to a CSV file.
    \item \textbf{IDE integration:} The software module shall operate as a plugin integrated into the existing web IDE.
    \item \textbf{Automated execution:} Consistency checking shall trigger automatically upon every modification or save of a requirement file.
    \item \textbf{Visual highlighting:} Conflicting requirements shall be highlighted directly within the web IDE editor.
    \item \textbf{Diagnostic tooltips:} Hovering over a highlighted requirement shall display a tooltip listing all conflicting specifications along with an explanation of the underlying causes.
\end{itemize}

\section{Implementation}
\label{sec:implementation}

We select Java~\cite{java_docs} as the primary implementation language due to its seamless interoperability with Xtend~\cite{xtend_docs}, the language used to build existing extensions for the EDTL web IDE. Because Xtend has limited tooling support in modern code editors, implementing the core analysis engine in Java improves development efficiency and maintainability.

For symbolic manipulation and analysis of Boolean expressions, the module utilizes the LogicNG library~\cite{logicng_docs}, which provides the following capabilities:
\begin{itemize}
    \item Simplification of Boolean formulas (e.g., reducing $A \land \neg A \mapsto \text{false}$ or $A \land A \mapsto A$);
    \item Validity and satisfiability checking (determining whether formulas are identically true or identically false);
    \item Caching of evaluated formulas for reuse via \texttt{FormulaFactory} instances.
\end{itemize}

The module accepts a list of \texttt{Req} objects, each encapsulating a requirement's identifier, six attributes, and complete formal semantics. For every pair of requirements, the \texttt{decide} function is invoked. Initially, individual requirements are checked for tautology and contradiction using an LTL formula generator~\cite{ltl_gen2024}. Subsequently, the seven inconsistency conditions defined in Section~\ref{sec:rules} are evaluated sequentially: requirement attributes are substituted into the analytical condition templates, and the resulting Boolean expressions are checked for validity using LogicNG.

When a conflict is detected, \texttt{decide} does not terminate immediately; instead, it appends a diagnostic description of the violated condition to the result object. This ensures that users are presented with a comprehensive list of all violated conditions rather than only the first encountered conflict. The overall verification output is stored in a nested collection of type \texttt{SequencedMap<String, SequencedMap<String,Result> >}; \texttt{SequencedMap} is an insertion-ordered variant of the \texttt{Map} interface. This structure facilitates tabular report generation while preserving the original declaration order of requirements from the \texttt{.edtl} source file. Requirement identifiers serve as keys for both outer and inner maps, while the inner map values store the corresponding \texttt{Result} objects.

The consistency-checking module was integrated into the web IDE and Language Server developed in~\cite{kozlova2024}. The frontend of the web IDE is built on Eclipse Theia~\cite{theia_docs}, an extensible IDE framework offering file system navigation, text search, integrated terminal access, and code editing features.

\begin{figure}[htbp]
    \centering
    \includegraphics[width=\columnwidth]{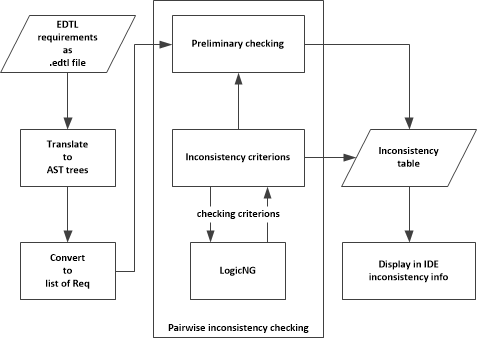}
    \caption{Consistency-checking workflow for a list of EDTL requirements.}
    \label{fig:ide_pipeline}
\end{figure}

The backend core of the environment is the EDTL Language Server, implemented in Java and Xtend. Running alongside the web IDE, the Language Server encapsulates the syntactic and semantic analysis logic for EDTL. The end-to-end consistency-checking pipeline within the environment is illustrated in Fig.~\ref{fig:ide_pipeline}.

\begin{figure}[htbp]
    \centering
    \includegraphics[width=\columnwidth]{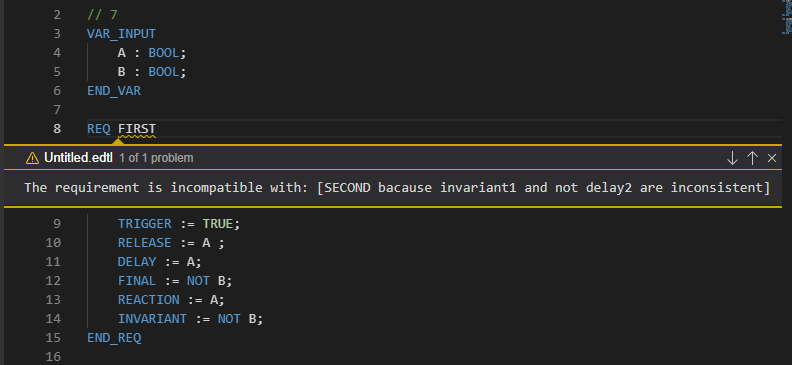}
    \caption{Highlighting of an inconsistent requirement in the web IDE.}
    \label{fig:ide_highlight}
\end{figure}

Whenever a file with the \texttt{.edtl} extension is edited, the web IDE transmits its updated contents to the Language Server. The server parses the text to construct an Abstract Syntax Tree (AST), which is then passed to the syntax validator containing our consistency-checking module. During data preparation, an AST traversal filter extracts a list of \texttt{Term} objects encoding the requirement semantics. Prior to running the analyzer, internal formula representations are converted from \texttt{Term} instances into LogicNG \texttt{Formula} objects. Once analysis completes, conflicting requirements are flagged in the editor as warnings. Hovering over a warning reveals a tooltip enumerating the conflicting specifications and explaining the reasons for each conflict. An example of inconsistency highlighting in the EDTL web IDE is shown in Fig.~\ref{fig:ide_highlight}.

\section{Testing of the Consistency-Checking Software}
\label{sec:testing}

To evaluate the developed module, we implemented a synthetic EDTL requirement generator capable of producing random specification pairs that satisfy predefined logical criteria.

Python was chosen for the generator due to its rapid prototyping capabilities and mature symbolic computation libraries supporting operator overloading. Boolean expressions were constructed and manipulated using the SymPy library, whose logical simplification and analysis features closely mirror those of LogicNG on the Java platform.

\begin{figure}[htbp]
    \centering
    \includegraphics[width=0.9\columnwidth]{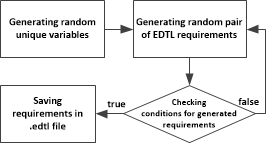}
    \caption{Flowchart of the random EDTL requirement generation algorithm.}
    \label{fig:generator_flowchart}
\end{figure}

For each test pair, the generator first creates a random alphabet of two to ten propositional variables. Using these variables, it synthesizes 12 random Boolean formulas --- six attributes for each of the two requirements. The flowchart of the requirement generation algorithm is presented in Fig.~\ref{fig:generator_flowchart}.

Each individual Boolean formula is generated via a recursive procedure (Listing~\ref{lst:random_formula}). At each recursion step, the algorithm randomly chooses either to apply a binary logical operator (\texttt{And} or \texttt{Or}) and recursively generate two subexpressions, or to return a leaf literal (a randomly selected variable or its negation).

\begin{lstlisting}[language=Python, caption={Function for generating a random Boolean formula.}, label={lst:random_formula}]
def random_boolean_formula(variables, depth=3, prob_literal=0.3):
    if depth == 0 or random.random() < prob_literal:
        var = random.choice(variables)
        return var if random.random() > 0.5 else ~var

    left = random_boolean_formula(variables, depth - 1, prob_literal)
    right = random_boolean_formula(variables, depth - 1, prob_literal)
    op = random.choice([sp.And, sp.Or])
    return op(left, right)
\end{lstlisting}

Next, the generated pair is tested against a target inconsistency condition --- or checked for mutual consistency --- depending on the desired test class. Listing~\ref{lst:sympy_condition} illustrates the encoding of the fourth inconsistency condition using SymPy.

\begin{lstlisting}[language=Python, caption={Example encoding of an inconsistency condition using the SymPy library.}, label={lst:sympy_condition}]
condition4 = lambda r1, r2: (
    (r1["RELEASE"] >> r2["FINAL"])
    & ~(r1["RELEASE"] & r2["INVARIANT"])
    & ~((r1["RELEASE"] | r2["FINAL"])
        >> (r2["RELEASE"] | r2["REACTION"]))
)
\end{lstlisting}

If a generated pair fails to satisfy the target criterion, the synthesis loop repeats iteratively until a valid pair is obtained. Once a matching pair is found, its attributes are serialized into valid EDTL syntax and saved to an .edtl file. These test files are then used to verify the behavior of the web IDE plugin. Beyond this evaluation, the generator serves as a reusable utility for future EDTL tooling development, as it can synthesize requirement pairs conforming to arbitrary user-defined logical constraints.

For experimental validation, we generated a benchmark suite of 500 requirement pairs: 50 inconsistent pairs for each of the seven conditions defined in Section~\ref{sec:rules}, plus 150 consistent pairs. Test generation was executed in the free tier of Google Colaboratory~\cite{google_colab} and took approximately one hour. Running the consistency-checking analyzer across the entire 500-pair benchmark required less than two minutes and confirmed accurate detection of all injected conflicts.

\begin{figure}[htbp]
    \centering
    \includegraphics[width=\columnwidth]{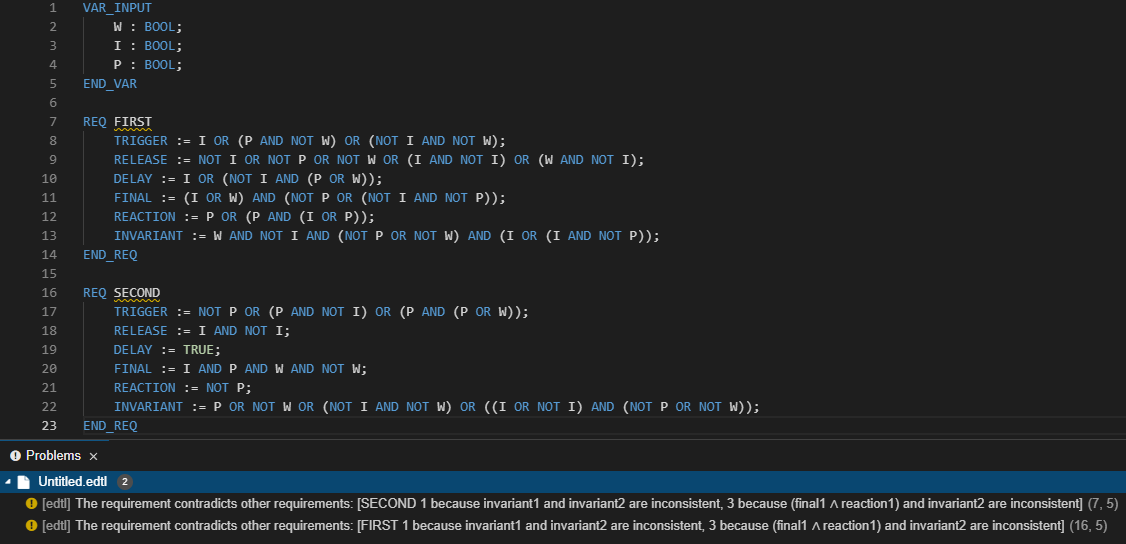}
    \caption{Generated pair of inconsistent EDTL requirements in the web IDE.}
    \label{fig:generated_pair}
\end{figure}

Fig.~\ref{fig:generated_pair} shows a generated pair of EDTL requirements loaded into the web IDE. This pair simultaneously violates the first and third inconsistency conditions: the identifiers of the conflicting specifications are underlined in yellow, and the diagnostic panel displays a detailed explanation of the detected contradictions.

\section{Conclusion}
\label{sec:conclusion}

In this work, we achieved our primary objective by developing a syntactically oriented method for consistency checking of EDTL requirement sets adapted to the updated formal semantics of the language. To accomplish this goal, the following tasks were completed:
\begin{enumerate}
    \item Analyzed the updated formal semantics of EDTL and earlier static verification algorithms;
    \item Formulated functional and non-functional requirements for the consistency-checking software tool;
    \item Defined analytical inconsistency rules and designed a pairwise consistency-checking algorithm;
    \item Implemented the consistency-checking module in Java and integrated it into the EDTL web IDE;
    \item Conducted experimental validation of the tool's accuracy and runtime performance.
\end{enumerate}

Embedding the consistency checker directly into the development environment enables engineers to identify logical contradictions early in the specification phase, thereby improving specification quality and reducing the risk of critical defects in later stages of cyber-physical system development. Furthermore, the synthetic EDTL requirement generator created for testing provides standalone practical value and can be leveraged to benchmark future tools for EDTL specification analysis.

\section*{Acknowledgment}

This work was supported by the Russian Ministry of Education and Science, project 125022803031-1. 

\end{document}